\documentclass[twocolumn, twocolappendix]{aastex7}
\usepackage[capitalise]{cleveref}

\newcommand\kms{km$\,$s$^{-1}$}
\newcommand\msun{M_\mathrm{\odot}}

\newcommand\uma{UMaIII/U1}
\newcommand\mlim{150}
\newcommand\mlomass{800}

\shorttitle{Evidence that Ursa Major III/UNIONS 1 Is a Galaxy}
\shortauthors{Chandra \& Dalal}

\graphicspath{{./}{fig/}}

\begin{document}

\title{No Stream in Gaia DR4: Evidence that Ursa Major III/UNIONS 1 Is a Galaxy}

\author[0000-0002-0572-8012]{Vedant Chandra}
\altaffiliation{NASA Hubble Fellow}
\affiliation{MIT Kavli Institute for Astrophysics and Space Research, 70 Vassar St, Cambridge, MA 02139, USA}
\email{chandra@mit.edu}

\author[0000-0001-9180-9726]{Neal Dalal}
\affiliation{Perimeter Institute for Theoretical Physics, 31 Caroline Street N., Waterloo, Ontario, N2L 2Y5, Canada}
\email{ndalal@pitp.ca}

\correspondingauthor{Vedant Chandra}
\email{chandra@mit.edu}

\begin{abstract}

\noindent
Ursa Major III/UNIONS 1 (UMaIII/U1) is the most extreme ultra-faint satellite system known around the Milky Way.
It remains uncertain whether this system is a star cluster or the nearest, tiniest dark-matter-dominated dwarf galaxy. 
N-body simulations predict that for a star cluster to survive over the $\gtrsim 10$~Gyr stellar age of the system, UMaIII/U1 is the stripped remnant of a much more massive cluster that lost most of its stars. 
These stripped stars should be detectable as a tidal stream around the remnant. 
We perform a search for this stream in \textit{Gaia} DR4, sampling over the phase-space uncertainties of the system across several models of the Milky Way's gravitational potential. 
No significant excess of stars is found along any plausible stream track, excluding at $95\%$ confidence the least-massive surviving star cluster models by a factor of five in stream stellar mass. 
These results imply that either the system arrived on its present orbit within the past 3~Gyr --- implausible given its inner-halo orbit --- or that it is a dwarf galaxy tidally protected by dark matter. 
The dwarf galaxy nature of UMaIII/U1 would place some of the tightest constraints on the particle physics of dark matter, motivating more detailed spectroscopic observations of similar systems at the threshold of galaxy formation. 

\end{abstract}

\section{Introduction} \label{sec:intro}

The faintest dwarf satellite galaxies around the Milky Way represent the extreme low-mass threshold of galaxy formation, and are ancient relics of star formation in the early Universe \citep[e.g.,][]{Simon2007, Bovill2009, Frebel2014, Simon2019}. 
They are also among the most dark matter (DM) dominated systems known, providing a unique window into the population of low-mass DM subhalos that surround our galaxy \citep[e.g.,][]{Simon2007, Strigari2008, Willman2011, DrlicaWagner2019, Nadler2020, Nadler2021, Nadler2021unified, Bechtol2022, Nadler2026review}. 
The identification and characterization of the faintest satellite galaxies around the MW therefore represents one of the most promising avenues to understand the extreme low-mass regime of galaxy formation, and the physical nature of DM itself. 

The most extreme satellite system yet known is Ursa Major III/UNIONS 1 (UMaIII/U1; \citealt{Smith2024}), a compact $r_h = 3$~pc system with a total luminosity of $\approx 10\,L_\odot$ at a heliocentric distance $d_\odot = 10 \pm 1$~kpc. 
This system was discovered in deep imaging from the Ultraviolet Near Infrared Optical Northern Survey (UNIONS; \citealt{Gwyn2025}), and originally interpreted as a DM-dominated dwarf galaxy on the basis of its large velocity dispersion, which implied a total mass-to-light ratio $M/L \approx 6500\,M_\odot/L_\odot$ \citep{Smith2024}.
However, subsequent spectroscopic evidence from \cite{Cerny2026} revised this initial estimate and placed a 95\% upper limit on the velocity dispersion $\sigma_v < 2.3$~\kms{}. 
They also placed an upper limit on the metallicity dispersion of the system $\sigma_\mathrm{[Fe/H]} < 0.35$ dex, concluding that there is no positive observational evidence for dark matter in UMaIII/U1 \citep{Willman2012}. 
However, the true nature of this system remains ambiguous \citep{Cerny2026, Cerny2026a}. 

%[importance of U1 for DM]
The nature of this satellite has significant implications for dark matter physics.  
If confirmed as a galaxy embedded in its own dark matter subhalo, UMaIII/U1 would impose significant constraints on dark matter properties, in some cases the tightest constraints by large factors.  
For example, the existence of a galaxy as small as UMaIII/U1 within a halo composed of ultra-light dark matter (ULDM; \citealt{Hu2000}) requires the mass of the dark matter particle to be $m_{\rm DM}>8\times 10^{-18} \, {\rm eV}$ \citep{May2025}, a nearly 30-fold increase over existing constraints \citep{Dalal2022}.  
Similarly, UMaIII would be the darkest known galaxy \citep{Errani2024}, which would --- if a velocity dispersion is measured --- enable stringent constraints on DM annihilation or decay into Standard Model particles via indirect detection searches across an enormous range of the electromagnetic spectrum
\citep{Crnogorcevic2024,Zhao2024,Boddy2024,Abe2025}.
On the other hand, if UMaIII/U1 is instead a star cluster without significant dark matter content, then it does not constrain dark matter properties.  

One challenge to the interpretation of UMaIII/U1 as a star cluster is how such a low-mass system could survive the tidal influence of the MW at its current orbit close to the Galaxy ($r_\mathrm{peri} \approx 13$~kpc, $r_\mathrm{apo} \approx 33$~kpc) \citep{Errani2024, Errani2024b}. 
\cite{Devlin2025} used N-body simulations to demonstrate that a substantial population of stellar remnants could facilitate the survival of UMaIII/U1, if the cluster's initial mass was $\approx 6 \times 10^3\,M_\odot$. 
\cite{RostamiShirazi2025} show that this system could survive if it harbors a substantial population of black holes, but this requires an even larger initial cluster mass of $\approx 10^5\,M_\odot$. 
\cite{Vladimir2026} present direct N-body simulations of \uma{}, finding that even in the most favorable circumstances, an initial cluster mass $\gtrsim 3000\,M_\odot$ is required to retain a surviving remnant after $10$~Gyr.

\cite{Vladimir2026} demonstrate that in all of these scenarios, \uma{} needs to lose $\gtrsim 3000\,M_\odot$ in stellar mass to produce the current bound remnant, which should leave behind a substantial tidal stream along its orbit.  
Given precise measurements of the 6D phase space coordinates of \uma\ members \citep{Smith2024,Cerny2026} and well-constrained models of the gravitational potential near the Milky Way \citep{McMillan2017, Eilers2019, Cautun2020}, the orbit is well-known, especially in the vicinity of \uma.  
Similar searches for stellar streams along the expected orbits of known clusters have proven quite successful \citep{Chen2026}, yielding many newly discovered streams.  
\uma\ lies in a relatively sparse part of the sky, as does much of its orbital track, and its proper motion is quite distinctive from other stellar populations in its field, meaning that most of the contamination from foreground or background stars can be removed.  
Therefore, it is now timely to ask, where is the tidal stream of UMaIII/U1? 

In this work, we use new data from the fourth data release of the \textit{Gaia} Space Observatory \citep{GaiaCollaboration2016, GaiaCollaboration2022, GaiaCollaboration2026} to search for a tidal stream around \uma{}. 
We describe the dataset and analysis in $\S$\ref{sec:data}, present our results in $\S$\ref{sec:results}, and discuss our findings in $\S$\ref{sec:discuss}, concluding in $\S$\ref{sec:conclude}. 

\section{Data \& Analysis}\label{sec:data}

\subsection{\uma{} in \textit{Gaia} DR4}

\begin{figure*}
    \centering
    \includegraphics[width=\linewidth]{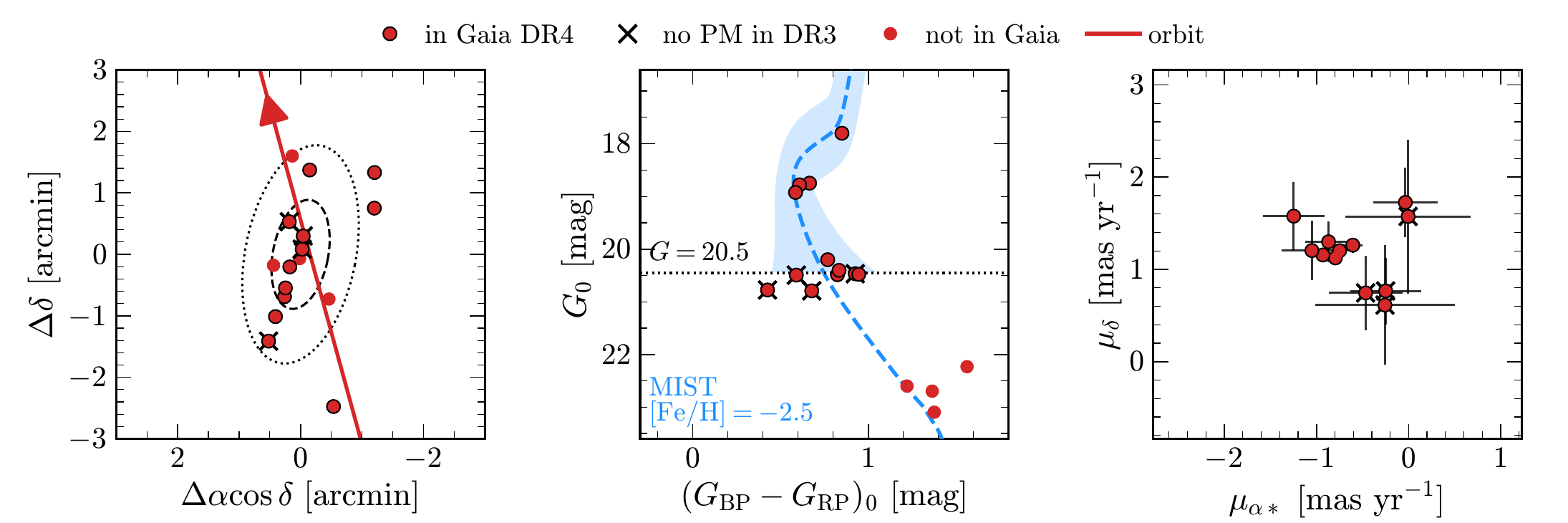}
    \caption{\textbf{\uma{} in \textit{Gaia} DR4.} \textbf{Left:} Confirmed spectroscopic members from \cite{Cerny2026} on-sky, with markers indicating their presence in \textit{Gaia} DR3 and DR4. Ellipses denote the half-light radius $r_\mathrm{h}$ and $2 r_\mathrm{h}$, and the system's orbital trajectory is indicated.
    \textbf{Middle:} Color-magnitude diagram of spectroscopic members with a MIST isochrone overlaid. The shaded blue region indicates the selection region used in this work down to a limiting magnitude of $G < 20.5$. 
    \textbf{Right:} DR4 proper motions of \uma{} members.
    }
    \label{fig:uma3}
\end{figure*}

We adopt the 16 \uma{} members from \cite{Cerny2026}, of which 12 are bright enough to be observed by \textit{Gaia}. 
Figure~\ref{fig:uma3} summarizes the \uma{} dataset in \textit{Gaia} DR4. 
The $\approx 3\times$ improved proper motion uncertainties in DR4 support the membership of all DR3 members from \cite{Smith2024} and \cite{Cerny2026}. 
We use DR4 to derive an inverse-covariance-weighted mean PM for the system. 
DR4 parallaxes are uninformative to improve the distance constraint, so the $d_\odot = 10 \pm 1$~kpc from \cite{Smith2024} is adopted. 
Assuming that the \textit{Gaia} sample of 12 members is complete down to $G < 20.7$, integrating a \cite{Kroupa2001} IMF with a [Fe/H]~$=-2.5$ MIST isochrone \citep{Choi2016, Dotter2016, Dotter2026} implies a total living stellar mass of $M_\ast \approx 65\,\msun$ in the bound remnant. 
This measurement is somewhat uncertain since the \textit{Gaia} magnitude limit lies close to the turnoff of the stellar population, where the number of stars grows steeply with magnitude. 
Developing a complete sample of \uma{} members fainter than the \textit{Gaia} limit will improve the precision of these estimates. 
We adopt $M_\ast = 50\,\msun$ as the present-day living bound mass in the \uma{} remnant. 

\subsection{Stream Search Tracks}\label{sec:streamsim}

With the present-day phase-space position of \uma{} defined from \textit{Gaia} DR4, we convert it to Galactocentric coordinates assuming a solar Galactocentric distance $R_0=8.122$\,kpc \citep{GRAVITY2018}, height
$z_\odot=20.8$\,pc \citep{Bennett2019} and velocity
${v}_\odot=(12.9, 245.6, 7.78)$\,\kms\ \citep{Drimmel2018}.
Orbits and stream tracks are calculated using the \texttt{agama} package in Python \citep{Vasiliev2019}.
We adopt a fiducial gravitational potential for the MW using the \texttt{MilkyWayPotential2022} from \cite{gala}, adding a $1.5 \times 10^{11}\,M_\odot$ LMC \citep{Besla2007, Kallivayalil2013, Erkal2019a, Shipp2021} as a \cite{Hernquist1990} profile halo. 
The trajectory of the LMC is calculated by integrating the present-day coordinates of the LMC \citep{VanDerMarel2014, Pietrzynski2019, Luri2021} with \cite{Chandrasekhar1943} dynamical friction in \texttt{agama}, producing a time-varying MW+LMC potential in which tidal streams can be simulated. 
We use the \uma{} orbit in this potential to define a great-circle coordinate frame $\phi_{1,2}$ that is best-aligned with the orbit. 

Since the orbital trajectory of \uma{} is dependent on the assumed gravitational potential of the MW, we perform our analysis across a family of potentials with varying components: we consider the \cite{McMillan2017}, \cite{Cautun2020}, and \cite{Bovy2015} MW potentials, as well as Hernquist LMCs of $1$ and $2\times10^{11}\,\msun$, an NFW-like $1.5\times10^{11}\,\msun$ LMC \citep{Navarro1997}, a no-LMC variant, $0.8\times$ and $1.2\times$ MW DM halo mass variants,  and two tilting disk variants \citep[e.g.,][]{Nibauer2024}. 
We also compute variants with a rotating bar \citep{Portail2017, Sormani2022}, and a growing MW disk with a $3 \times 10^{11}\,M_\odot$ LMC to match the most aggressive model of \cite{Vladimir2026}. 
The choice of LMC has the largest effect on the orbit of \uma{} in terms of the considered potentials, but the phase-space uncertainties (particularly distance) have a larger effect on the tracks. 

Stream tracks are simulated using the particle-spray algorithm of \cite{Chen2025}, which releases stream particles at the Lagrange points of the cluster at each $1$~Myr timestep with a 3D Gaussian velocity distribution calibrated to N-body simulations.
All calculations in this work are performed using 100 stream track samples drawn from the phase-space uncertainty distribution of \uma{} in each of 14 gravitational potentials, for a total of 1400 trial stream tracks.
Distances are sampled from $\mathcal{N}(10, 1)$ (\citealt{Smith2024}, the dominant uncertainty), radial velocities from $\mathcal{N}(89.0, 0.6)$ \citep{Cerny2026}, and proper motions from the inverse-covariance-weighted mean distribution derived from the 12 \textit{Gaia} DR4 members. 
Although particle spray simulations are used to generate realistic stream tracks, for our reported mass constraints we use simplified stream templates that are uniformly distributed in $\phi_1$, described further in $\S$\ref{sec:search}. 
This produces conservative estimates --- since realistic streams cluster more strongly near their progenitors --- that can more straightforwardly be compared to future simulations and varied mass loss histories.

\subsection{Searching for Streams in \textit{Gaia} DR4}\label{sec:search}

\begin{figure}
    \centering
    \includegraphics[width=\linewidth]{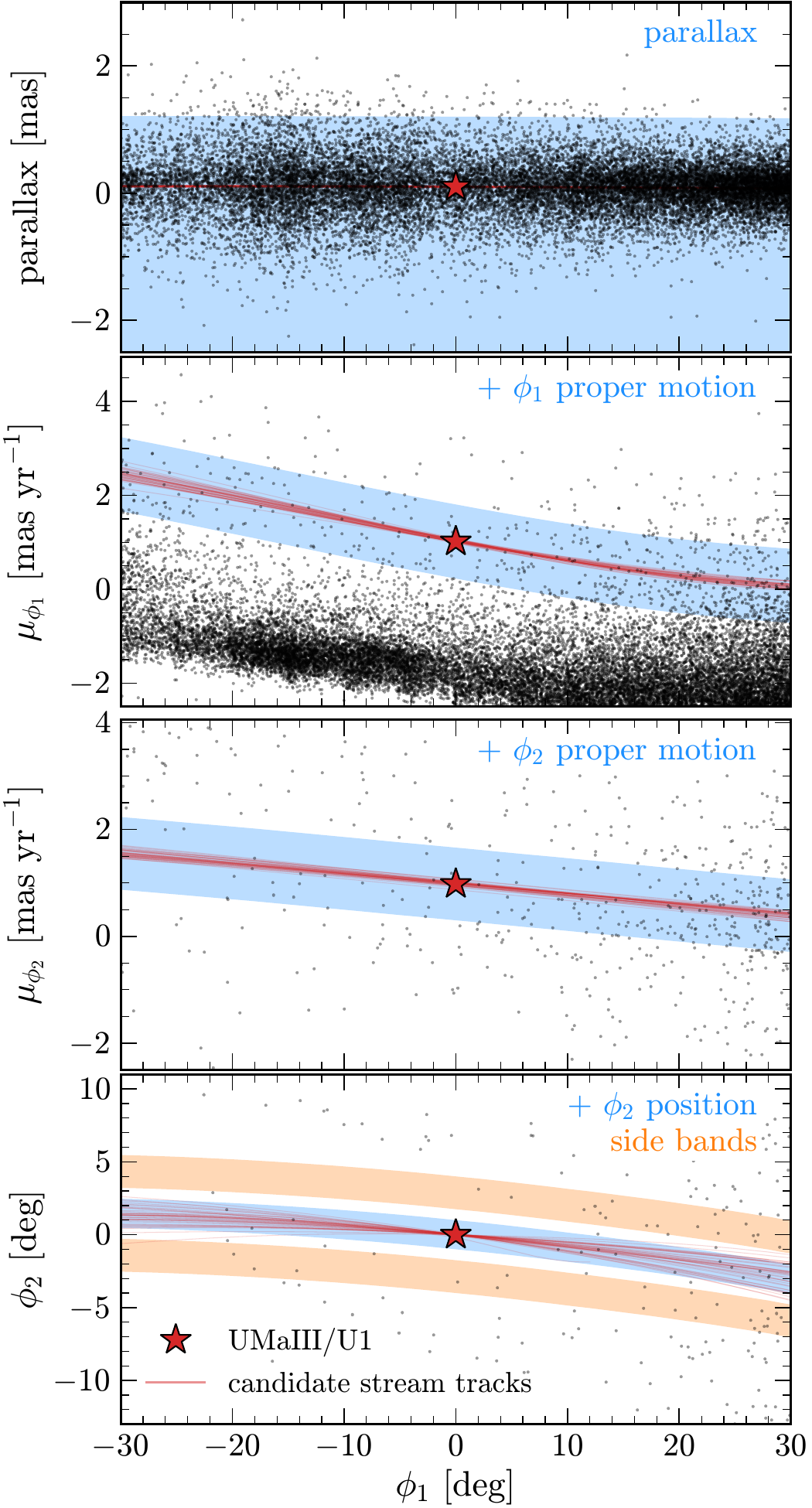}
    \caption{\textbf{Selection of \textit{Gaia} stars along a representative stream track for \uma{}.}
    Blue regions show successive selections in parallax, proper motions, and sky positions. 
    The orange regions are used to estimate the local background and search for an excess of stream stars. 
    A random subset of other stream tracks similarly searched in this work --- a total of 1400 tracks sampled from the phase-space uncertainties across various potential models --- are shown for comparison.
    }
    \label{fig:orbit}
\end{figure}

With candidate stream tracks defined from $\S$\ref{sec:streamsim}, we search the  \textit{Gaia} DR4 dataset for stars uniformly distributed along the tidal stream of \uma{}. 
Quasars from the \textit{Gaia} DR4 quasar reference frame catalog are removed. 
Known MW satellites are masked using the Local Volume Database \citep{Pace2025}, and the central $0.15^\circ$ around \uma\ is excluded.
Figure~\ref{fig:orbit} illustrates this search procedure for one candidate stream track. 
All stars with $-75^\circ  < \phi_1 < 60^\circ$ and $13 < G < 20.5$ are queried along each track, with the faint limit being chosen to simplify the selection function of the data; fainter stars are subject to more uncertain, spatially-varying selection function driven by \textit{Gaia's} scanning law. 
We also require that each source has BP and RP photometry, reliable astrometry (\texttt{RUWE}$<1.4$), and zero-point-corrected \citep{Lindegren2026} parallax less than $1/d_{\rm track}+3\sigma_\varpi$~mas, removing foreground stars. 
First, stars are selected on the CMD to have colors consistent (at the $2\sigma$ level) with a selection box drawn around a [Fe/H]~$=-2.5$ MIST isochrone, as shown in Figure~\ref{fig:uma3}.
Observed photometry is de-reddened using the dustmaps of \cite{Schlegel1998}, re-calibrated by \cite{Schlafly2011}, and the isochrone selection is performed at the $\phi_1$-dependent distance modulus along the predicted stream track.  
Stars are then selected to match the proper motion of the stream track as a function of $\phi_1$, to within $3\sigma$ of their reported uncertainties including a $0.15$~mas/yr floor to be inclusive of bright stars with small proper motion uncertainties. 
Stars that pass all these cuts are shown in the bottom panel of Figure~\ref{fig:orbit}. 
Stars with $|\Delta \phi_2| < 1^\circ$ of the track are counted in the `stream' sample, with $1.75 < |\Delta \phi_2| < 4^\circ$ regions on either side serving as background comparison fields. 

In order to compare a predicted stream mass to the data, we forward-model a template stream through the selection function of our data. 
We use a template that is uniform in $\phi_1$, and has a Gaussian with $0.6^\circ$ width in $\phi_2$.
This width is conservatively wider than the N-body simulations, in case the real streams experience broadening due to internal or external mechanisms that are not modeled \citep[e.g.,][]{Weatherford2026}. 
The only free parameter is the stream's living stellar mass $M$, the mass contained in stars alive today, not including remnants. 
The template is populated down to $G < 20.5$ by sampling a \cite{Kroupa2001} IMF and matching stars to a [Fe/H]~$=-2.5$ MIST isochrone \citep{Choi2016, Dotter2016, Dotter2026}. 
Simulated stars are matched to observed stars with similar $G$ magnitudes, assigned corresponding uncertainties, and passed through the data quality and stream track cuts described above. 
Finally, each star is weighted by the completeness of our catalog: the fraction of \textit{Gaia} sources at a given magnitude $G$ that have BP/RP photometry and reliable astrometry. 
This completeness $c(G)$ is empirically calculated in 5 bins of $G$ and applied to our simulated streams --- it ranges from $0.82$--$0.97$. 
The resulting model predicts the number of observed `stream' stars in each of $9$ $\phi_1$ bins and $5$ $G$ bins (for $45$ bins in total) as a function of the stellar mass $M$. 

For a given stream stellar mass, the excess of the data counts over the area-scaled side-band background (bottom panel of Figure~\ref{fig:orbit}) are compared to the forward-modeled counts with a Poisson likelihood in each bin. 
The stellar mass at which the data are inconsistent with the model is adopted as the $95\%$ upper limit for a given stream track, and this calculation is repeated for each of the 1400 stream tracks described in $\S$\ref{sec:streamsim}. 
We report limits from the worst-case track, corresponding to the most conservative limit across all plausible tracks. 
We reiterate that although we use particle-spray models to generate stream search tracks, our limits are quoted in terms of mass uniformly distributed along these tracks, enabling a generic comparison to varied mass-loss histories and future simulations. 
Realistic stream models are more centrally-concentrated near the progenitor clusters --- which would tighten the limits presented here --- so the uniform template is another conservative choice. 

We validate our stream search methodology in Appendix~\ref{sec:controls} by recovering several known streams in \textit{Gaia} DR4 --- Leiptr, GD-1, ATLAS-Aliqa Uma, and Palomar 5 --- and deriving mass estimates consistent with their literature membership catalogs. 

\subsection{Stellar Mass and Survival with N-Body Simulations}\label{sec:nbody}

Full N-body simulations can be used to derive a lower limit on the initial cluster mass that is capable of surviving until today and leaving behind a remnant whose mass is consistent with the observed stellar mass in \uma. 
We run simulations that largely follow the approach of \citet{Vladimir2026}.  
We model \uma\  as a star cluster with collisional $N$-body simulations using \textsc{PeTar} \citep{PeTar}, including single and binary stellar evolution from \textsc{SSE}/\textsc{BSE} \citep{Hurley2000,Hurley2002} with the updates of \citet{Banerjee2020}. 
Clusters start as $W_0 = 5$ \citet{King1966} models generated with \textsc{mcluster} \citep{Kupper2011}, with the \citet{Baumgardt2023} IMF, $Z = 10^{-4}$, initial masses of $\sim$1--6$\times10^{3}$~M$_\odot$ and half-mass radii of 0.5--5~pc.  
We evolved clusters in a range of evolving potentials using several fits from the literature \citep{Gomez2010,McMillan2017,Cautun2020} and various LMC masses, accounting for the Milky Way's reflex motion \citep{Vasiliev2021a}, starting from \uma's present-day position and velocity \citep{Smith2024,Cerny2026} integrated backwards in time. 
Stripped stars are followed to the present day, and their Gaia magnitudes are taken from a 12~Gyr PARSEC isochrone \citep{Bressan2012}.

Searching over the vast parameter space of cluster initial conditions and host potentials to find the lowest-mass initial cluster consistent with \uma's state today would be an  expensive endeavor, however we can simplify this search in several ways.
First, note that a cluster that loses its massive black holes tends to survive for longer times \citep{Breen2013,Giersz2019,Wang2020b,Gieles2023,Vladimir2026}.  For a lower limit, we can therefore assume that all massive black holes rapidly escape the cluster, e.g.\ due to natal kicks.  For clusters without massive black holes, we find that nonzero primordial binary fractions tend to speed up cluster dissolution slightly, by reducing the relaxation time, and we therefore set the initial binary fraction to zero, although binaries subsequently form dynamically.  For these clusters without initial binaries or black holes, we find that setting the initial half-light radius to a fixed fraction of the cluster's Jacobi radius (effectively a tidal radius) at pericenter also maximizes survival times, $r_h \approx 0.07 r_J$, close to the transition between the isolated and tidal regimes identified by \citet{Gieles2008}.  Smaller initial sizes decrease the relaxation time, speeding dissolution, while more extended clusters are tidally stripped faster.  

\citet{Smith2024} report that the age of the \uma\ stellar population is more than $11$~Gyr, but since shorter ages allow for smaller initial masses, we assume a 10 Gyr age.  
To place conservative limits, we assume the most aggressive Milky Way model of \citet{Vladimir2026}.  
This model contains a low-mass Milky Way that grows in time following \citet{Gomez2010},
with all masses scaled by $e^{-0.7z}$ and the halo concentration by $(1+z)^{-1}$
\citep{Wechsler2002}, together with a $3\times10^{11}$~M$_\odot$ LMC on its first infall.
Because the tidal field is weaker at early times, clusters survive longer.
The minimum initial mass needed to reach \uma's present state is $M \approx 3200 \, M_\odot$, which we adopt as the lowest-mass cluster model that can produce a surviving \uma{} remnant after $10$~Gyr. 
This model produces $\approx 800\,M_\odot$ in living stellar mass along a $\approx 70^\circ$ long tidal stream. 

\section{Results}\label{sec:results}

\begin{figure*}
    \centering
    \includegraphics[width=0.9\linewidth]{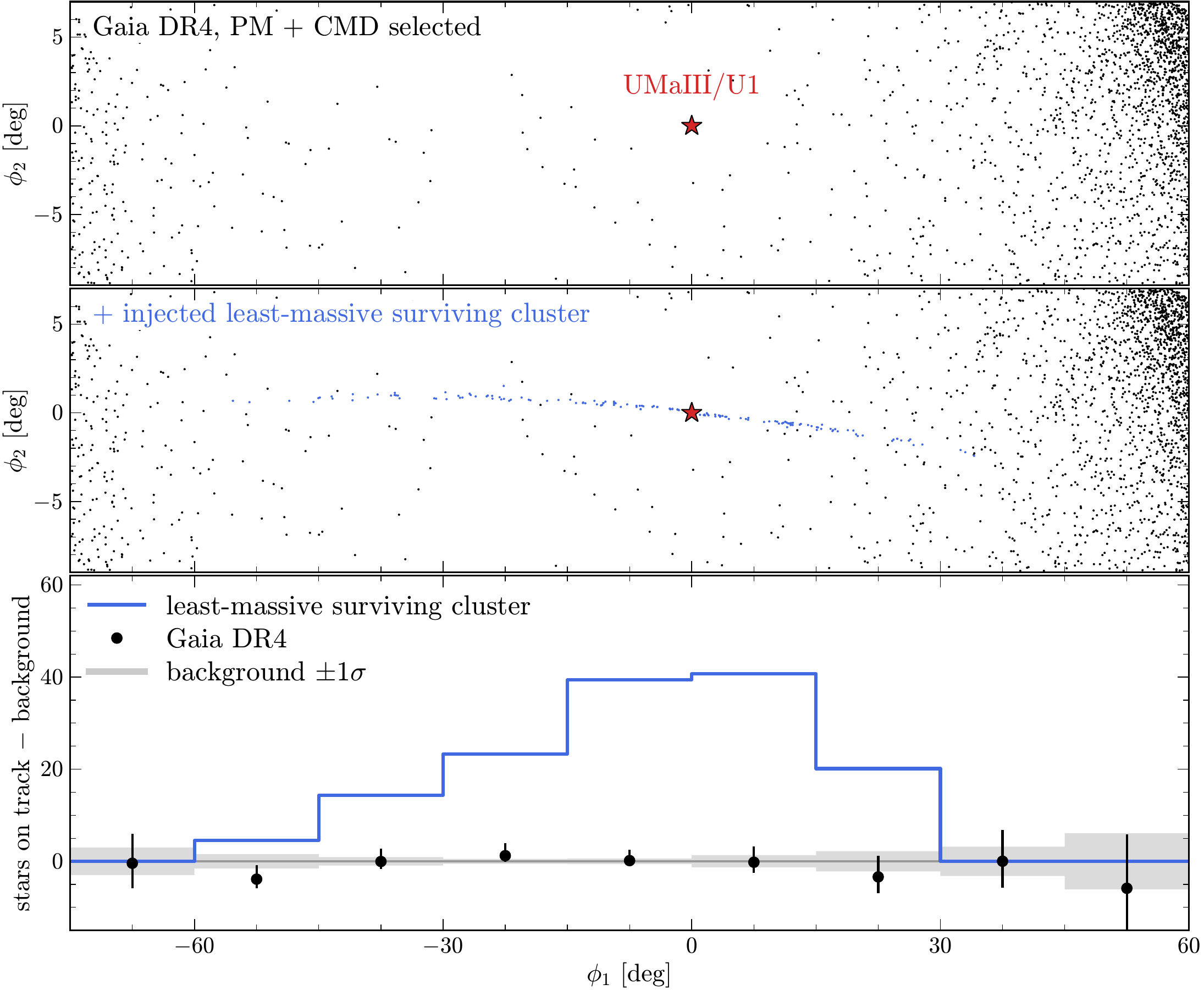}
    \caption{\textbf{No tidal stream is detected around \uma{} in \textit{Gaia} DR4.}
    \textbf{Top:} Observed stars passing the CMD and PM selections shown in Figure~\ref{fig:orbit} (black points). 
    \textbf{Middle:} The observed field with a simulated stream injected into the data through our selection function (blue points). 
    This stream originates from the least-massive $\approx 3200\,M_\odot$ N-body cluster simulation that survives over the $10$~Gyr lifetime of \uma{}. 
    \textbf{Bottom:} Background-subtracted excess counts along the stream track, compared to predictions from the simulated stream. 
    }
    \label{fig:stream}
\end{figure*}

Figure~\ref{fig:stream} shows \textit{Gaia} DR4 stars surrounding \uma{} that match the CMD selection shown in Figure~\ref{fig:uma3} and the broad astrometric selections shown in Figure~\ref{fig:orbit}. 
The background increases at positive $\phi_1$ since the proper motion of the stream track in that region becomes more similar to that of field halo stars (second panel of Figure~\ref{fig:orbit}). 
No excess of stars along the orbit of \uma{} is visible. 
In the middle panel of Figure~\ref{fig:stream}, the least-massive surviving star cluster simulation ($\S$\ref{sec:nbody}; $\approx 3200\,\msun$) is injected and passed through our selection function and quality cuts. 
This model, representative of the least-massive cluster models that can produce a surviving remnant after $10$~Gyr, is firmly ruled out by the \textit{Gaia} data.

\begin{figure}
    \centering
    \includegraphics[width=\linewidth]{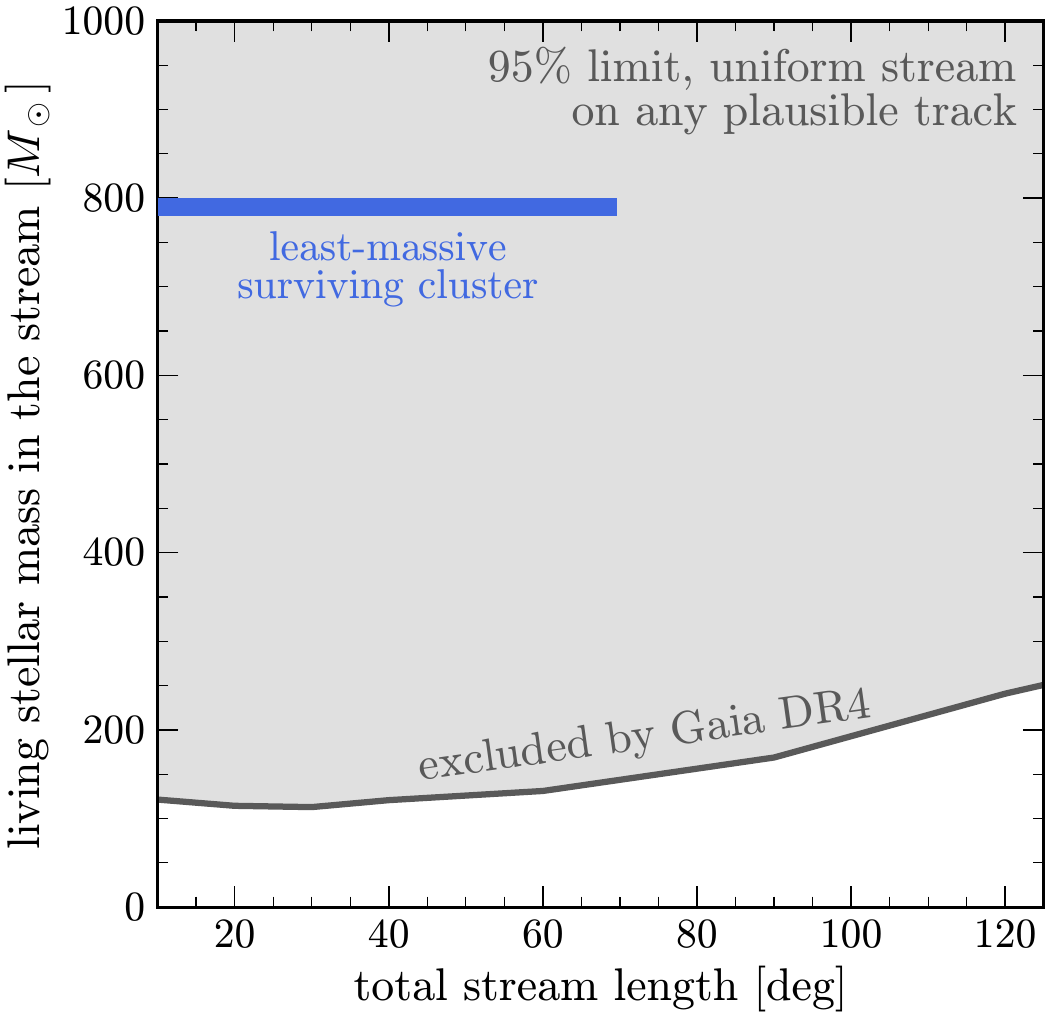}
    \caption{\textbf{\textit{Gaia} DR4 limit on the amount of stellar mass uniformly distributed along any plausible stream track around \uma{}.}
    For $\approx 70^\circ$ long streams \textit{Gaia} rules out $\gtrsim \mlim\,M_\odot$ in living mass along any stream track, whereas the lowest-mass star cluster simulations that survive over $10$~Gyr predict $\approx \mlomass\,M_\odot$ streams.
    }
    \label{fig:unif}
\end{figure}

We derive a formal limit on the stellar mass contained along all plausible \uma{} stream tracks, as described in $\S$\ref{sec:search}. 
We use a uniform stream model --- which is conservative, since realistic streams would be more centrally-concentrated around the cluster --- so that our data constraints can be generically compared to predictions from any simulations. 
The resulting limits on the living stellar mass contained along a given stream length around \uma{} are shown in Figure~\ref{fig:unif}. 
Along any plausible stream track across all potentials and phase-space realizations, \textit{Gaia} DR4 excludes $\gtrsim \mlim\,M_\odot$ distributed over the $\approx 70^\circ$ long stream predicted to form over $10$~Gyr by N-body cluster simulations.
However, the lowest-mass $M \approx 3200\,M_\odot$ cluster that can plausibly survive over $10$~Gyr would predict $\approx \mlomass\,M_\odot$ stellar mass in the tidal stream ($\S$\ref{sec:nbody}; see also \citealt{Vladimir2026}). 

The uniform-stream limits along any plausible track therefore exclude the least-massive surviving cluster models by a factor of $5\times$ in living stellar mass along the stream. 
We emphasize that these limits are deliberately conservative, adopting the largest uniformly-distributed stellar mass excluded along any plausible stream track. 
If instead we search for the $\phi_1$ distribution of the stream from the N-body simulation --- more centrally-concentrated near \uma{} (Figure~\ref{fig:stream}) --- \textit{Gaia} DR4 excludes that model by a factor of $\approx 10\times$ in living stellar mass. 
The tidal streams produced by the models of \cite{Devlin2025} and \cite{RostamiShirazi2025} would be even more massive than the N-body models shown here, and are strongly excluded as well.

\begin{figure}
    \centering
    \includegraphics[width=\linewidth]{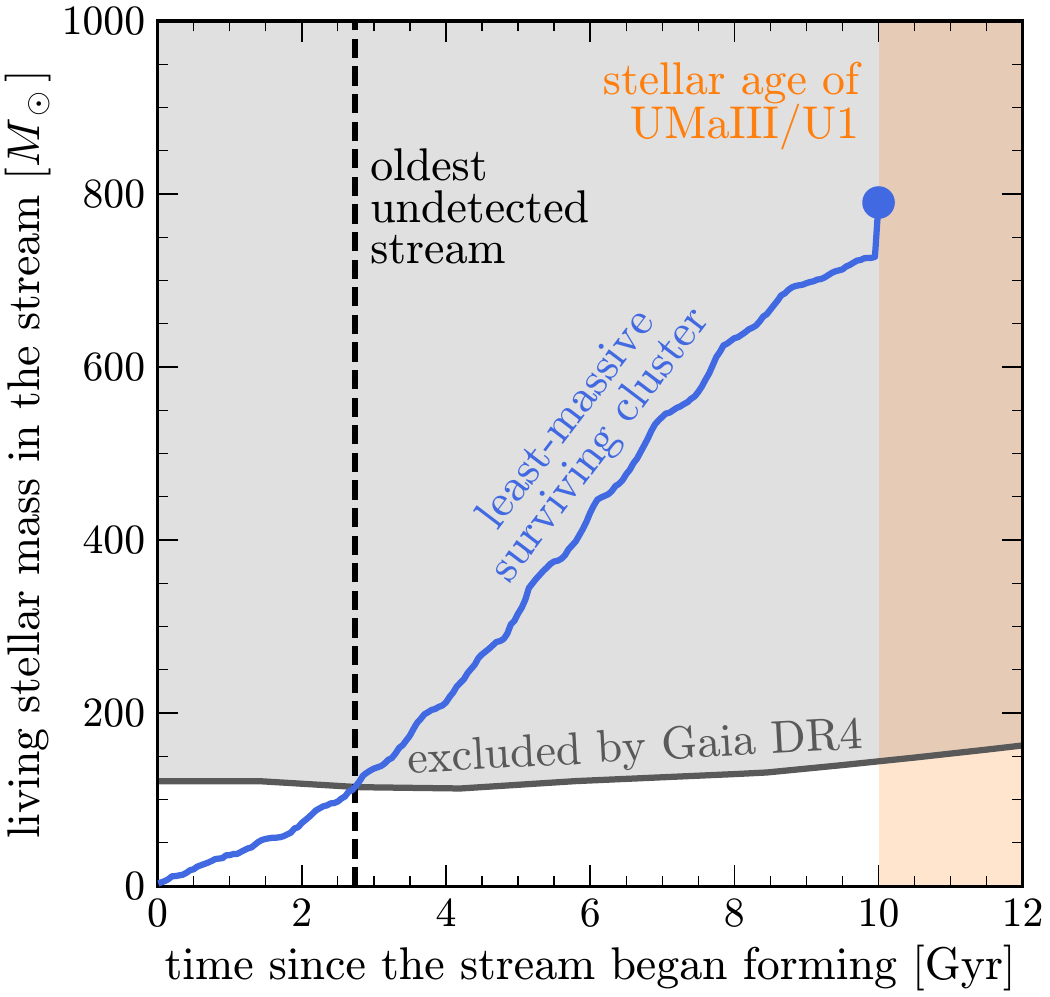}
    \caption{\textbf{\textit{Gaia} DR4 limit on how much time \uma{} could have spent on its orbit.}
    Assuming the mass lost by the simulated star cluster (blue curve) is spread uniformly along a linearly-growing stream, the oldest undetected cluster stream began disrupting $\approx 3$~Gyr ago, in contrast with the $> 10$~Gyr age of the \uma{} stellar population. 
    }
    \label{fig:timing}
\end{figure}

The exclusions shown in Figures~\ref{fig:stream}--\ref{fig:unif} assume N-body star cluster models that have evolved over the presumed $\approx 10$~Gyr lifetime of the system, motivated by the stellar age of the system. 
One way to circumvent these limits is if the system arrived on its present orbit much more recently, and consequently had an even lower initial cluster mass. 
We investigate this possibility in Figure~\ref{fig:timing}. 
We use the debris that the $N$-body cluster lost in its last $X$~Gyr as a proxy for a cluster that arrived $X$~Gyr ago, spread uniformly over a length $L=X \times 7.1^\circ\,{\rm Gyr}^{-1}$ (fit to the growth rate of the $N$-body stream). 
Again, this is a conservative choice, since realistic stream stars would cluster near the progenitor.

This model enables us to forecast the detectable stars (and the $\phi_1$ length over which they are distributed) for any given initial dissolution time, indicated by the blue curve in Figure~\ref{fig:timing}. 
The grey region indicates streams that are excluded by our \textit{Gaia} DR4 data, again taking the most conservative limit across plausible stream tracks. 
The crossover point corresponds to the oldest and most massive cluster that could produce an undetected tidal stream through recent arrival, and it occurs $\approx 3$~Gyr ago. 
That is, clusters that arrive on the orbit of \uma{} more than $\gtrsim 3$~Gyr ago and survive to the present-day would have produced streams detectable by \textit{Gaia} DR4. 

The scenario in which \uma{} arrived on its present orbit $\lesssim 3$~Gyr ago is not plausible, however.  
\uma{} resides on an orbit confined to the inner halo, with $r_\mathrm{peri} \approx 13$~kpc and $r_\mathrm{apo} \approx 33$~kpc. 
Even a $\sim 10^3\,M_\odot$ object cannot arrive at this orbit via dynamical friction, so it requires a much more massive host satellite to carry it there. 
There are no known host satellites that could have carried \uma\ into the Milky Way and then placed it on its orbit $\approx 3$~Gyr ago.  
The orbital plane of \uma{} is almost perpendicular to that of the Sagittarius dwarf galaxy, with its angular momenta being far outside the typical selections for Sagittarius debris \citep{Johnson2020a}. 
Objects brought in by the LMC lie on far more energetic orbits \citep{Patel2020}. 
All other significant merger events in our Galaxy's history are hypothesized to have occurred $\gtrsim 8$~Gyr ago \citep{Belokurov2018a, Helmi2018, Naidu2020, Bonaca2020, Woody2025}. 
Therefore, the recently-arrived cluster hypothesis remains unlikely. 

\section{Discussion}\label{sec:discuss}

The non-detection of a stream in Gaia DR4 data strongly disfavors the cluster hypothesis for \uma.  
The alternative explanation is that \uma\ is an ultra-faint dwarf galaxy protected from tidal disruption by its own extended dark matter subhalo \citep{Willman2012}. 
The required halo densities needed to prevent significant stellar mass loss are consistent with $\Lambda$CDM predictions; a wide range of halo masses can keep \uma{} bound while satisfying the current best velocity dispersion limits for \uma{} \citep{Ludlow2016, Errani2021, Errani2024b, Errani2024, Cerny2026}. 

However, the CDM interpretation of \uma\ has its own challenges.  
One interesting point raised by \citet{Errani2025,Errani2026} is that at the stellar velocity dispersion and half-light radius observed in \uma, dynamical friction can be significant for observed stars, with inspiral times of order Gyrs for $M\sim 0.8\, M_\odot$, far below the ages of the stars.  \citet{Hernandez2025} have argued that this is evidence against dark matter in \uma.  
We instead find that in CDM the initial size of the galaxy must be $\sim 3\times$ larger than the size today, consistent with sizes expected for ultra-faint dwarfs \citep{Kravtsov2022,Manwadkar2022}.  
Using N-body simulations of star particles of mass $m_*=0.7 \,M_\odot$ placed within NFW halos with dark matter particles of mass $m_d=0.01\,M_\odot$, 
we have confirmed that initial projected half-light radii $R_h \sim 7$--$11\,$pc give present-day stellar distributions consistent with \uma\ as observed today, for stellar velocity dispersions in the range $\sigma_* \sim 0.5$--$2\,{\rm km\,s}^{-1}$.  
Such models would not lose a substantial amount of stellar mass through tidal stripping and are therefore consistent with the stream non-detection from \textit{Gaia} DR4. 
The required initial size scales with stellar velocity dispersion as $r_{\rm init} \propto \sigma_*^{-0.3}$.  
This may appear somewhat fine-tuned, but arguably the same tuning of initial conditions is needed to match any other galaxy or star cluster observed today.  
It is worth noting that this significant dynamical friction does not weaken the bound on ultra-light dark matter mentioned above, since the cooling effect from friction is far smaller than solitonic heating (neglected in that bound) at the lower limit.

These bounds could be improved significantly by improving the velocity dispersion constraints for \uma{} and other similar systems. 
In models of ultra-light dark matter (ULDM; \citealt{Hu2000}), the interpretation of \uma\ as an ultra-faint dwarf galaxy in a dark matter subhalo would immediately raise the lower limit on the mass of the dark matter particle by a factor of nearly 30, to $m_{\rm DM} \gtrsim 8\times 10^{-18}$ eV.
The lower bound on the  mass of the dark matter particle should approximately scale with the upper limit on stellar velocity dispersion as $m_{\rm DM} \propto \sigma_*^{-2/3}$  \citep{Dalal2022}.  
The limit of $m_{\rm DM}>8\times 10^{-18}$ eV uses $\sigma_*=1.9\pm1.4\, {\rm km\,s}^{-1}$, so a stronger limit of (for example) $\sigma_\ast<1\, {\rm km\,s}^{-1}$ would be expected to strengthen the lower limit on ULDM to $m_{\rm DM}>1.2\times 10^{-17}$ eV.

A detection of the stellar velocity dispersion would additionally constrain dark matter physics in other ways.  
At present, with only an upper limit on $\sigma_*$, no constraint from \uma\ can be derived on dark matter annihilation \citep{Fisher2025}.  
With a measurement of $\sigma_*$, the constraint on the cross-section for s-wave annihilation scales like $\langle \sigma v\rangle \propto J^{-1}\propto \rho_{\rm DM}^{-2} \propto \sigma_*^{-4}$ \citep{Pace2019}, allowing an immediate translation of previous bounds derived assuming $\sigma_*=3.7 \, {\rm km\, s}^{-1}$ \citep{Crnogorcevic2024}.

Higher precision spectroscopy --- for example from the Via Survey \citep{Via2026} --- would be invaluable to further investigate the nature of \uma{} and other ambiguous ultra-faint compact systems \citep{Cerny2026a}.
In addition to improving limits on the measured velocity dispersion, these observations can search for additional dwarf galaxy signatures like metallicity dispersions and elemental abundances \citep[e.g.,][]{Willman2012, Simon2019, Cerny2026a}. 
Furthermore, although the nearby distance of \uma{} enables a strong constraint on its stellar stream with \textit{Gaia} data, more distant systems would likely yield much weaker limits from \textit{Gaia}. 
However, wide-field spectroscopy around these systems can deliver a deeper search for stripped companions belonging to a tidal stream, extending the tidal survivability constraints to distant ultrafaint systems \citep{Vladimir2026}.
Upcoming imaging surveys from the Vera Rubin Observatory \citep{Tsiane2025,Cerny2026b} and the Nancy Grace Roman Space Telescope \citep{Sanderson2026} are expected to discover dozens more candidate ultra-faint dwarf galaxies, making this a vital opportunity for next-generation spectroscopy. 

\section{Conclusions}\label{sec:conclude}

We have searched for a tidal stream around the ultra-faint compact system Ursa Major III/UNIONS 1 in \textit{Gaia} DR4. 
Our main conclusions are as follows:

\begin{enumerate}

    \item \textit{Gaia} DR4 proper motions confirm the membership of all 12 \textit{Gaia} members of \uma{} from \cite{Cerny2026} --- of which 4 lacked proper motions in \textit{Gaia} DR3 --- and improve the mean proper motion measurement of \uma{} (Figure~\ref{fig:uma3}). 

    \item Particle-spray simulations are used to generate candidate stream tracks over a variety of static and time-evolving potentials including the effect of the LMC, rotating bar, tilting disk, and growing MW. 
    We search the \textit{Gaia} DR4 dataset for stars matching the predicted tidal stream of \uma{} on the CMD, in proper motions, and on-sky (Figure~\ref{fig:orbit}).

    \item By modeling the selection function of \textit{Gaia}, we inject simulated stream stars into the dataset.
    The \textit{Gaia} DR4 data visibly exclude the least-massive star clusters that are able to survive over the $\gtrsim 10$~Gyr stellar age of \uma{} in N-body simulations (Figure~\ref{fig:stream}). 

    \item Uniformly distributing mass along candidate stream tracks, we exclude at $95\%$ confidence stellar populations with $\gtrsim \mlim\,M_\odot$ spread over a $\approx 70^\circ$-long \uma{} stream along any plausible track. 
    The least-massive surviving N-body models predict $\approx \mlomass\,M_\odot$ living stars in the stream, $5\times$ the DR4 exclusion limit (Figure~\ref{fig:unif}). 

    \item Clusters that survive to the present day without producing streams detectable by \textit{Gaia} must have started disrupting at the present orbit of \uma{} less than $\lesssim 3$~Gyr ago (Figure~\ref{fig:timing}).
    This disruption time is in strong tension with the $\gtrsim 10$~Gyr age of the \uma{} stellar population. 

    \item No plausible mechanism exists that would have deposited \uma{} on its inner-halo $r_\mathrm{apo} \approx 33$~kpc orbit within the past $\lesssim 3$~Gyr. 
    Tidal survival therefore challenges the star cluster interpretation of \uma{}, supporting its interpretation as the nearest, tiniest dwarf galaxy. 
    
\end{enumerate}

\begin{acknowledgments}

\noindent
We are grateful to 
Ana Bonaca,
Will Cerny,
Charlie Conroy,
Alex Ji,
Andrey Kravtsov,
Jacob Nibauer,
and Anya Phillips 
for conversations and feedback that improved this work.

This project was conceptualized at the 2026 ITC Frontiers Workshop on Small-Scale Probes of Dark Matter, and developed in part at the 2026 Gaia Relay in New York City, hosted by the Center for Computational Astrophysics of the Flatiron Institute.  
We thank the Institute for Theory and Computation at the Harvard-Smithsonian Center for Astrophysics for their hospitality.
Support for this work was provided by NASA through the NASA Hubble Fellowship grant HST-HF2-51600.001-A awarded by the Space Telescope Science Institute, which is operated by the Association of Universities for Research in Astronomy, Incorporated, under NASA contract NAS5-26555.
Research at Perimeter Institute is supported in part by the Government of Canada through the Department of Innovation, Science and Economic Development Canada and by the Province of Ontario through the Ministry of Colleges and Universities.
This work has made use of data from the European Space Agency (ESA) mission {\it Gaia} (\url{https://www.cosmos.esa.int/gaia}), processed by the {\it Gaia} Data Processing and Analysis Consortium (DPAC, \url{https://www.cosmos.esa.int/web/gaia/dpac/consortium}). Funding for the DPAC has been provided by national institutions, in particular the institutions
participating in the {\it Gaia} Multilateral Agreement.
This research has made extensive use of NASA's Astrophysics Data System Bibliographic Services.

Anthropic's Claude Opus 5.5 model was used to generate code and figures for this analysis, perform literature reviews, and proof-read the manuscript. 
No AI-generated text is used in this manuscript, and the authors are fully responsible for the text and results. 

\end{acknowledgments}

\software{\texttt{agama} \citep{Vasiliev2019},
\texttt{astropy} \citep{AstropyCollaboration2013, AstropyCollaboration2018, AstropyCollaboration2022},
\texttt{gala} \citep{gala},
\texttt{matplotlib} \citep{Hunter2007}, 
\texttt{mcluster} \citep{Kupper2011},
\texttt{numpy} \citep{Harris2020}, 
\texttt{PeTar} \citep{PeTar},
\texttt{scipy} \citep{Virtanen2020}
}

\facilities{Gaia}

\bibliographystyle{aasjournal}
\bibliography{chandra,bib}

\clearpage
\appendix

\section{Recovering Known Streams}\label{sec:controls}

We demonstrate the efficacy of our search technique by recovering known streams --- Leiptr, GD-1, ATLAS-Aliqa Uma, and Palomar-5 \citep{Odenkirchen2001, Grillmair2006, Li2021aau, Ibata2019} --- with a similar search technique as that described in this paper.
For each stream, we select members from \cite{Ibata2024} that lie within $1.1^\circ$ of a central point on the stream ($11$--$25$ stars), and calculate their mean phase-space coordinates as a proxy for a central `cluster' anchor.
For Pal-5, we mask out the cluster itself and use stream member stars just beyond the cluster. 
We then perform a blind search for these streams following the same methodology shown in Figure~\ref{fig:stream}, selecting stars with proper motions consistent with the stream track from our fiducial potential.

\begin{figure}
    \centering
    \includegraphics[width=\linewidth]{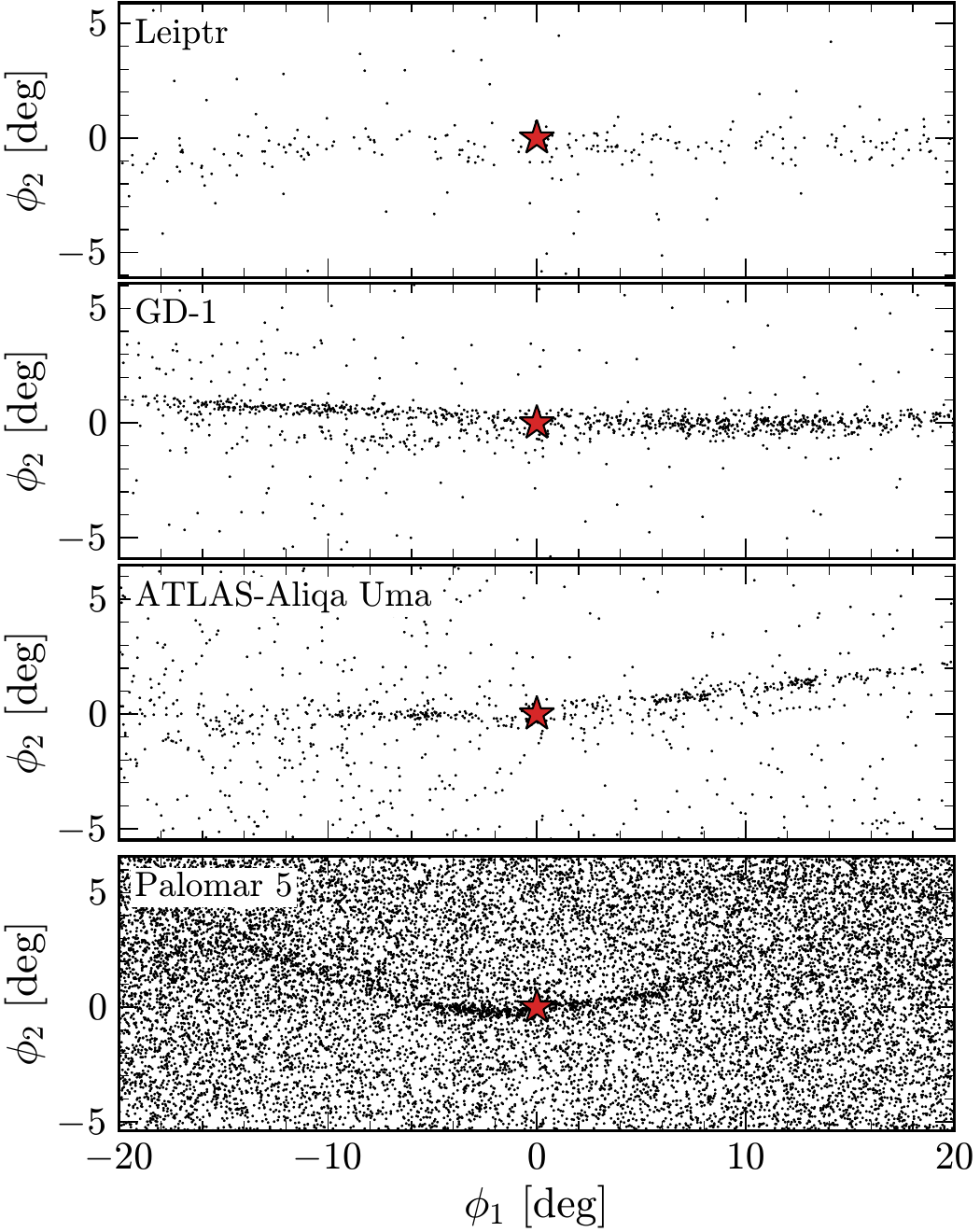}
    \caption{\textbf{Recovering known stellar streams with our search technique.} 
    Treating the phase-space position of central members as phase-space anchors and searching along the stream track in our fiducial potential recovers several known streams in \textit{Gaia} DR4.}
    \label{fig:controls}
\end{figure}

Figure~\ref{fig:controls} shows the resulting selected stars on-sky. 
The blind search based on the central anchor confidently recovers all these known streams. 
The Leiptr stream is the closest analog to the low-mass star cluster model we show in Figure~\ref{fig:stream}, in terms of the number of excess stream stars. 
This comparison validates our methodology of searching for stream members across plausible stream tracks based on central phase-space coordinates and potential models (see also \citealt{Chen2026}). 
Furthermore, we calculate the stellar mass implied by the on-track stream excess and compare them to those inferred with the membership catalogs of \cite{Ibata2024}, finding agreement to within $60\%$ in all cases except Pal-5, whose literature membership appears to be under-estimated by a factor of $\approx 4$.  
Since the literature estimates rely on shallower DR3-era data, and Palomar-5 has a particularly low contrast against its background (lower panel of Figure~\ref{fig:controls}), our new DR4-based selection is likely more complete.
We conclude that the forward model presented here is robust for our purposes, particularly for the low-background case of \uma{} (Figure~\ref{fig:stream}). 

\end{document}